\documentclass[10pt,twocolumn]{article}

\usepackage[T1]{fontenc}
\usepackage[utf8]{inputenc}
\usepackage{times}
\usepackage[top=0.85in,bottom=0.85in,left=0.68in,right=0.68in,columnsep=0.25in]{geometry}
\usepackage{amsmath,amssymb}
\usepackage{booktabs,array}
\usepackage{graphicx}
\usepackage{algorithm,algorithmic}
\usepackage{listings}
\usepackage{xcolor}
\usepackage{tikz}
\usetikzlibrary{positioning,arrows.meta,shapes.geometric}
\usepackage{microtype}
\usepackage[colorlinks=true,citecolor=blue,linkcolor=blue,urlcolor=blue]{hyperref}

\definecolor{codebg}{rgb}{0.96,0.96,0.97}
\definecolor{codeframe}{rgb}{0.82,0.84,0.88}
\definecolor{kwcolor}{rgb}{0.10,0.28,0.65}
\definecolor{cmcolor}{rgb}{0.35,0.42,0.46}

\title{\textbf{MarkFuse: Language-Agnostic Synthesis of Fused Kernels\\from Declarative Markdown Expressions}}

\author{Harsh Kumar}

\date{}

\makeatletter
\renewcommand\section{\@startsection{section}{1}{\z@}%
  {-3.5ex \@plus -1ex \@minus -.2ex}%
  {2.3ex \@plus .2ex}%
  {\normalfont\Large\bfseries\raggedright}}
\renewcommand\subsection{\@startsection{subsection}{2}{\z@}%
  {-3.25ex \@plus -1ex \@minus -.2ex}%
  {1.5ex \@plus .2ex}%
  {\normalfont\large\bfseries\raggedright}}
\renewcommand\subsubsection{\@startsection{subsubsection}{3}{\z@}%
  {-3.25ex \@plus -1ex \@minus -.2ex}%
  {1.5ex \@plus .2ex}%
  {\normalfont\normalsize\bfseries\raggedright}}
\makeatother

\begin{document}

\maketitle

\begin{abstract}
We present \textbf{MarkFuse}, a compiler infrastructure that enables developers to author \textbf{arbitrary fused kernels} simply as mathematical expression sequences in plain \textbf{Markdown}—so they no longer need to worry about memory planning, scratchpad allocation, or execution scheduling when writing fused operators. Paired with a declarative \textbf{JSON hardware description}, MarkFuse uses the target architecture configuration to automate \textbf{memory and scratchpad planning}, \textbf{consumer-first scratchpad-maximizing scheduling}, and \textbf{DMA--compute overlap scheduling}, and emits the corresponding scheduled \textbf{MLIR}—delegating native target generation strictly to the downstream \textbf{MLIR $\to$ LLVM $\to$ ASM} toolchain. A three-level Markdown specification composes 34 SIMD primitives (\texttt{f16}, \texttt{f32}, \texttt{int8}, \texttt{int32}, \texttt{int64}), reusable custom ops (integrating custom hardware units via only Roofline-style memory and compute expressions), and multi-stage head-grouped graphs, while pluggable memory-planning, scheduling, and hardware-heuristics modules keep intermediates in on-chip scratchpads to avoid unnecessary DDR traffic and overlap asynchronous DMA transfers with compute. Tested on an \textbf{Apple M4 machine} across controlled infrastructure ablations and C/Python usage examples spanning vLLM operators, DRAM-scale Gemma-4 blocks, and eight open-source HuggingFace LLMs compiled into single-kernel layers (\texttt{f32} and \texttt{f16}), MarkFuse cuts workspace footprints by \textbf{25.8\%--33.3\%}, eliminates up to \textbf{65.5--160.0\,KB} of intermediate DDR traffic via on-chip scratchpad promotion, delivers \textbf{3.81$\times$--11.36$\times$} matrix-unit gains from unchanged Markdown sources, reproduces FP32 WikiText-2 perplexity identically across all eight LLMs ($|\text{KL}| \le 1.59\times 10^{-8}$) and FP16 parity ($|\text{KL}| \le 3.34\times 10^{-4}$) while outperforming HF CPU Eager and \texttt{torch.compile} decode on five models (reaching \textbf{88.1\,tok/s} and beating Metal MPS on \texttt{SmolLM2-135M}), and achieves up to \textbf{3.41$\times$} speedup over Eager (\textbf{2.64$\times$} over \texttt{torch.compile}) on vLLM drop-in ops.
\end{abstract}


\noindent\textbf{Code \& Artifacts:} \url{https://github.com/harshvardhankumarh/MarkFuse}

\section{Introduction}
\label{sec:intro}

In recent years, custom operator fusion has become essential for saturating modern vector, matrix, and accelerator hardware across machine learning and array-computing workloads. However, authoring high-efficiency fused kernels remains disproportionately complex, forcing developers to couple their mathematical expressions to a specific host language frontend—such as Python AST/bytecode tracers, C++ template APIs, or vendor shader dialects—while simultaneously managing low-level execution concerns by hand.

Along these lines, existing compilation tooling has evolved along two complementary fronts. On one front, full-graph Ahead-of-Time (AoT) compilers like TVM~\cite{chen2018tvm}, IREE~\cite{iree2024}, MLIR~\cite{lattner2021mlir}, Rammer~\cite{ma2020rammer}, and Welder~\cite{shi2023welder}, alongside dynamic Just-in-Time (JIT) frameworks like PyTorch~2 / TorchInductor~\cite{ansel2024pytorch2}, optimize end-to-end programs cleanly within their respective host ecosystems. On another front, expressive kernel DSLs such as Triton~\cite{tillet2019triton}, Pallas~\cite{jaxpallas}, Halide~\cite{ragan2013halide}, ThunderKittens~\cite{spector2024thunderkittens}, Exo~\cite{ikarashi2022exo}, and Allo~\cite{chen2024allo} grant fine-grained control over tiling and intrinsics, yet still tie kernel specifications to Python or C++ frontends and frequently require explicit buffer placement, shared-memory sizing, or manual schedule rewrites.

Building on these advances, there is a compelling opportunity for a standalone, \emph{frontend-agnostic kernel compilation infrastructure} where developers focus exclusively on \emph{what} expressions are fused rather than \emph{how} memory, scratchpads, and schedules are orchestrated. Specifically, writing arbitrary fused kernels as portable expression DAGs in plain Markdown completely avoids tying kernel definitions to any programming language or runtime frontend, while emitting canonical MLIR, LLVM IR~\cite{lattner2004llvm}, assembly (\texttt{.s}), and self-contained C/C++ libraries allows the compiled kernels to be embedded directly into either AoT C++ runtimes or JIT Python frameworks~\cite{kwon2023vllm}.

Towards this goal, we introduce \textbf{MarkFuse}, an extensible kernel-synthesis compiler driven by three-level Markdown expression files and declarative JSON hardware configurations. A major contribution of this work is relieving kernel authors from memory planning, scratchpad allocation, and scheduling: developers merely write the mathematical operation sequence in Markdown, while MarkFuse reads core counts, memory hierarchy, scratchpad budgets, DMA channels, and hardware units from the target JSON specification to automate \textbf{memory/scratchpad planning}, \textbf{consumer-first scratchpad-maximizing scheduling} (keeping intermediate pools on-chip to minimize DDR traffic), and \textbf{DMA--compute overlap scheduling}, generating the corresponding scheduled \textbf{MLIR} while letting the standard \textbf{MLIR $\to$ LLVM $\to$ ASM} pipeline handle native target code generation. To keep research flexible, the memory-planning, scheduling, and heuristics modules are cleanly swappable by users; we present an interval-coloring and consumer-first scratchpad-promotion policy simply as one concrete example rather than a fixed system constraint, and run real Transformer models only as end-to-end usage examples validating the generated MLIR (tested on an \textbf{Apple M4 machine}). In summary, this work contributes a declarative three-level Markdown interface in which developers specify only the operation sequence without manual memory management or scheduling (\S\ref{sec:dsl}); an architecture-driven planning framework featuring swappable memory-planning, consumer-first DDR-avoiding scheduling, and DMA--compute overlap modules whose sole core output is scheduled MLIR (\S\ref{sec:planning}); clean lowering from that scheduled MLIR through \textbf{MLIR $\to$ LLVM $\to$ ASM} alongside thin AoT/JIT usage wrappers (\S\ref{sec:codegen}); and an evaluation tested on Apple M4 combining core infrastructure ablations with single-kernel full-layer LLM (\texttt{f32}/\texttt{f16}), Gemma-4, and vLLM usage examples (\S\ref{sec:eval}). The complete MarkFuse compiler, Markdown kernel library, target JSON descriptors, and benchmark examples are publicly available at \url{https://github.com/harshvardhankumarh/MarkFuse}.

\paragraph{Paper Organization.}
Section~\ref{sec:related} contrasts MarkFuse with existing compilers, fusion frameworks, memory planners, and kernel DSLs. Section~\ref{sec:overview} outlines the MLIR synthesis pipeline. Section~\ref{sec:dsl} defines the language-agnostic Markdown specification and IR lowering. Section~\ref{sec:planning} formalizes JSON target modeling, consumer-first scratchpad reuse, and DMA--compute overlap scheduling. Section~\ref{sec:codegen} details the emitted MLIR, downstream \texttt{MLIR $\to$ LLVM $\to$ ASM} lowering, and thin host usage wrappers. Section~\ref{sec:eval} evaluates the planning and MLIR pipeline alongside real-model usage examples on the Apple M4 machine, followed by limitations (\S\ref{sec:limitations}) and conclusion (\S\ref{sec:conclusion}).

\section{Background and Related Work}
\label{sec:related}

MarkFuse sits at the intersection of four research threads: algorithm--schedule separation and rewrite compilers, whole-graph AoT/JIT operator fusion, accelerator kernel DSLs, and static scratchpad/memory planning. Table~\ref{tab:related} compares MarkFuse against representative systems across these axes.
\paragraph{Algorithm--Schedule Separation, Polyhedral \& Functional Rewrite Compilers.}
A classic principle in domain-specific compilation is separating \emph{what} is computed from \emph{how} loops and memory are scheduled. \textbf{Halide}~\cite{ragan2013halide} pioneered decoupling array algorithm definitions from imperative scheduling primitives (loop splitting, tiling, vectorization, \texttt{compute\_at}). Polyhedral frameworks including \textbf{Pluto}~\cite{bondhugula2008pluto} and \textbf{Tiramisu}~\cite{baghdadi2019tiramisu} formalize affine loop nests to optimize parallelism and data locality systematically, while \textbf{Tensor Comprehensions}~\cite{vasilache2018tc} compiles mathematical Einstein-like formulas via polyhedral and Halide passes into CUDA. Functional data-parallel systems such as \textbf{Lift}~\cite{steuwer2017lift}, \textbf{Elevate}~\cite{hagedorn2020elevate}, and \textbf{Fireiron}~\cite{hagedorn2020fireiron} express computations as higher-order patterns transformed via compositional rewrite strategies, whereas \textbf{TVM}~\cite{chen2018tvm} and \textbf{Ansor}~\cite{zheng2020ansor} automate tensor program selection via evolutionary cost-model search. Unlike these frameworks—which couple mathematical specifications to Python/C++ frontends or require hand-authored schedule scripts, polyhedral commands, or multi-hour auto-tuning searches—\textbf{MarkFuse} adopts frontend-agnostic Markdown expressions paired with analytical, modular default planning modules driven directly by declarative JSON machine models.
\paragraph{Full-Graph AoT/JIT Compilers, Fusion Taxonomies \& Memory Planners.}
Production graph infrastructures—including \textbf{LLVM}~\cite{lattner2004llvm}, \textbf{MLIR}~\cite{lattner2021mlir}, \textbf{IREE}~\cite{iree2024}, and \textbf{PyTorch~2 / TorchInductor}~\cite{ansel2024pytorch2}—optimize whole computation graphs end-to-end. Recent fusion engines push inter-operator reuse further: \textbf{Rammer}~\cite{ma2020rammer} schedules holistic parallel rTasks across heterogeneous hardware units, \textbf{DNNFusion}~\cite{niu2021dnnfusion} classifies operators mathematically to automate loop and buffer fusion, and \textbf{Welder}~\cite{shi2023welder} builds a tile-graph model to optimize shared-memory traffic across fused stages. On the buffer-allocation side, \textbf{TelaMalloc}~\cite{maas2023telamalloc} formulates on-chip scratchpad assignment for ML accelerators using solver-backed liveness interference analysis, while \textbf{DeFiNES}~\cite{mei2023defines} analytically explores depth-first inter-layer scheduling spaces on cached DNN accelerators to minimize off-chip memory traffic. Rather than competing with whole-graph AoT/JIT runtimes or locking users into a single allocator or traversal heuristic, MarkFuse acts as a standalone \emph{kernel-level compiler} whose MLIR, assembly, and C ABI outputs embed directly inside graph compilers, while exposing memory planning, consumer-first stage ordering, and heuristics as pluggable modules so researchers can swap in algorithms such as TelaMalloc-style ILP, DeFiNES-inspired analytical schedulers, or greedy interval coloring.
\paragraph{Accelerator Kernel DSLs \& Exocompilation.}
Programmable kernel languages offer fine control over accelerator execution: \textbf{Triton}~\cite{tillet2019triton} automates GPU shared-memory coalescing inside a Python block DSL; \textbf{Pallas}~\cite{jaxpallas} brings explicit block/VMEM authoring to JAX on TPUs and GPUs; \textbf{ThunderKittens}~\cite{spector2024thunderkittens} embeds warp- and tile-level primitives cleanly inside C++/CUDA; \textbf{Exo}~\cite{ikarashi2022exo} externalizes hardware instructions for user-guided microkernel exocompilation; and \textbf{Allo}~\cite{chen2024allo} extends MLIR for composable spatial accelerator customization. Every one of these ties authoring to Python or C++ tooling and specific GPU/FPGA stacks. By contrast, MarkFuse keeps kernel authoring completely independent of programming-language frontends via plain Markdown and supports hybrid CPU SIMD/matrix engines alongside JSON-defined scratchpad accelerators from a unified specification.
\paragraph{Domain-Specific Serving \& Attention Engines.}
Industrial inference stacks such as \textbf{vLLM}~\cite{kwon2023vllm}, \textbf{FlashAttention}~\cite{dao2022flashattention,dao2024flashattention2}, \textbf{Flash-Decoding}~\cite{dao2023flashdecoding}, and \textbf{FlashInfer}~\cite{ye2025flashinfer} achieve state-of-the-art serving efficiency using expertly tuned CUDA/C++ kernels. Using Transformer blocks simply as a realistic validation case study, we show that multi-stage normalization, rotary, and split-KV attention kernels can be expressed cleanly in declarative Markdown without sacrificing integration into PyTorch/vLLM workflows.

\begin{table*}[t]
\centering
\caption{Comparison of MarkFuse with compiler, operator-fusion, memory-planning, and kernel-authoring frameworks.}
\label{tab:related}
\scriptsize
\setlength{\tabcolsep}{2.4pt}
\resizebox{\textwidth}{!}{%
\begin{tabular}{@{}llllll@{}}
\toprule
\textbf{System} & \textbf{Scope} & \textbf{Authoring Input} & \textbf{Memory \& Scheduling Control} & \textbf{Extensibility} & \textbf{Standalone Output} \\
\midrule
\textbf{Pluto / Tiramisu}~\cite{bondhugula2008pluto,baghdadi2019tiramisu} & Loop nests & C / C++ affine IR & Polyhedral ILP / schedule API & Schedule commands & C / obj / CUDA \\
\textbf{Halide / Fireiron}~\cite{ragan2013halide,hagedorn2020fireiron} & Pipelines / GEMM & C++ Func / DSL & Manual or beam schedules & C++ schedule API & C obj / ASM / CUDA \\
\textbf{Tensor Comp.} / \textbf{Lift / Elevate}~\cite{vasilache2018tc,steuwer2017lift,hagedorn2020elevate} & Kernels & Math / functional IR & Polyhedral / rewrite strategies & Rewrite strategy DSL & CUDA / OpenCL / C \\
\textbf{TVM / Ansor / Welder}~\cite{chen2018tvm,zheng2020ansor,shi2023welder} & Tensor / subgraph & Python TE / ONNX & Search + tile-graph planner & Custom templates & Module / shared lib \\
\textbf{DNNFusion / TelaMalloc}~\cite{niu2021dnnfusion,maas2023telamalloc} & Fusion / memory & Graph / IR buffers & Math fusion rules / ILP solver & Internal compiler pass & Runtime IR / plan \\
\textbf{Triton / Pallas / TK}~\cite{tillet2019triton,jaxpallas,spector2024thunderkittens} & GPU/TPU kernel & Python / C++ tiles & Explicit block / tile placement & Vendor passes / C++ & PTX / XLA / CUDA \\
\textbf{Exo / Allo}~\cite{ikarashi2022exo,chen2024allo} & Microkernel / FPGA & Python embedded DSL & User rewrite / spatial scripts & Hardware abstractions & C / HLS / RTL \\
\textbf{TorchInductor / IREE}~\cite{ansel2024pytorch2,lattner2021mlir,iree2024} & End-to-end graph & Python FX / MLIR & Cost model / transform dialects & Flags / MLIR passes & Cached lib / VMFB \\
\textbf{MarkFuse (Ours)} & \textbf{Arbitrary kernel} & \textbf{Language-free MD} & \textbf{Auto JSON + modular planners} & \textbf{Swappable planner/sched mods} & \textbf{MLIR, LL, ASM, C ABI, .so} \\
\bottomrule
\end{tabular}%
}
\end{table*}

\section{System Overview and Compilation Pipeline}
\label{sec:overview}

Figure~\ref{fig:pipeline} illustrates MarkFuse's end-to-end compilation workflow. Given a declarative Markdown kernel specification and a JSON target architecture description, the compilation driver executes five decoupled phases:

\begin{figure*}[t]
\centering
\begin{tikzpicture}[
  node distance=0.45cm and 0.42cm,
  box/.style={rectangle, draw=black!75, rounded corners=2pt, fill=blue!5, align=center, font=\scriptsize, minimum height=0.8cm, inner sep=3pt},
  art/.style={rectangle, draw=teal!75!black, rounded corners=2pt, fill=teal!6, align=center, font=\scriptsize, minimum height=0.7cm, inner sep=3pt},
  plug/.style={rectangle, draw=orange!80!black, dashed, rounded corners=2pt, fill=orange!6, align=center, font=\scriptsize, inner sep=2.5pt},
  arr/.style={-{Stealth[scale=0.8]}, thick, draw=black!70}
]
\node[box] (md) {\textbf{Markdown DSL}\\L0/L1/L2 Specs};
\node[box, right=0.55cm of md] (ir) {\textbf{Parser \& IR}\\Cycle check, Fold,\\Stage Split};
\node[box, below=0.32cm of ir] (arch) {\textbf{Arch JSON}\\SIMD, Cores, Matmul};
\node[box, right=0.55cm of ir] (plan) {\textbf{Planner \& Sched.}\\Scratchpad, Pools,\\DMA Overlap};
\node[plug, below=0.32cm of plan] (plugins) {Swappable Modules:\\Memory, Scheduling,\\Heuristics};
\node[box, right=0.55cm of plan] (mlir) {\textbf{MLIR Codegen}\\\texttt{vector<W$\times$T>}, \texttt{dma},\\AMX/SFU};
\node[art, right=0.55cm of mlir] (llvm) {\textbf{LLVM / Wrapper}\\\texttt{.cpu.mlir} $\to$ \texttt{.ll,.s,.o},\\Worker Runtime};
\node[art, below=0.32cm of llvm] (py) {\textbf{Runtimes}\\\texttt{.dylib/.so}, \texttt{ctypes},\\\texttt{torch.library}};

\draw[arr] (md) -- (ir);
\draw[arr] (arch.north east) -- (plan.south west);
\draw[arr] (ir) -- (plan);
\draw[arr] (plugins) -- (plan);
\draw[arr] (plan) -- (mlir);
\draw[arr] (mlir) -- (llvm);
\draw[arr] (llvm) -- (py);
\end{tikzpicture}
\caption{MarkFuse compilation pipeline transforming multi-level Markdown expressions and JSON hardware models into standalone MLIR, LLVM IR, assembly, persistent multi-core C/C++ shared libraries, and JIT/AoT wrappers.}
\label{fig:pipeline}
\end{figure*}
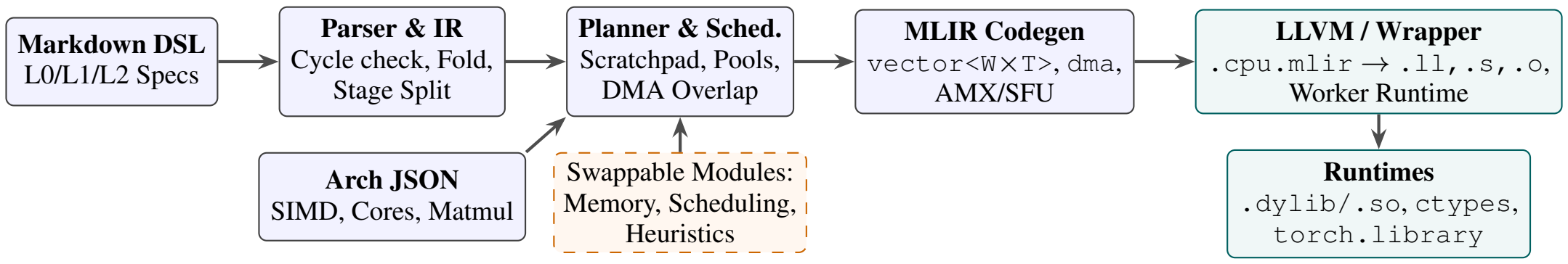

\begin{enumerate}
  \item \textbf{Multi-Level Markdown Parsing:} The front-end parser reads Level-1 \texttt{\#\# Custom Op} blocks (resolving cross-file \texttt{- **Imports**:} directives) and Level-2 \texttt{\#\# Fused Kernel} signatures into typed operator and kernel AST nodes.
  \item \textbf{Graph Expansion \& Stage Decomposition:} The IR builder expands custom ops recursively while rejecting cycles, validates tensor shapes and dtypes, folds \texttt{matmul(A, transpose(B))} into transposed-RHS bindings, and splits heterogeneous graphs into synchronization-minimal execution stages.
  \item \textbf{Architecture-Driven Planning:} Driven strictly by the JSON architecture specification, the modular planning, scheduling, and heuristics components size L1 scratchpad tiles, reserve aligned custom-unit buffers, compute a \textbf{consumer-first stage schedule} that promotes scratchpad-sized intermediate pools on-chip to minimize DDR traffic, and synthesize a pipelined DMA--compute overlap schedule.
  \item \textbf{Scheduled MLIR Emission:} The MLIR emitter generates canonical scheduled MLIR incorporating double-buffered \texttt{memref.dma\_start}/\texttt{wait} overlap, on-chip \texttt{memref.alloca} scratchpad promotion, vectorized \texttt{vector<W$\times$T>} loops, and hardware-unit calls.
  \item \textbf{Downstream Target Generation (\texttt{MLIR $\to$ LLVM $\to$ ASM}) \& Thin Usage Wrappers:} Standard \texttt{mlir-opt}, \texttt{mlir-translate}, and \texttt{llc} handle target optimization, vector-math lowering, register allocation, and native assembly (\texttt{.s}) / object (\texttt{.o}) code generation, with optional C/Python wrappers enabling real-model usage examples.
\end{enumerate}

\section{Multi-Level Markdown Kernel Language \& IR}
\label{sec:dsl}

\subsection{Level 0: SIMD-Portable Primitive Operations}

Level 0 establishes 34 registered primitive operations (30 canonical operations plus 4 scalar-broadcast aliases \texttt{*\_scalar}), covering:
\begin{itemize}
  \item \textbf{Unary (11):} \texttt{neg}, \texttt{abs}, \texttt{exp}, \texttt{log}, \texttt{sqrt}, \texttt{rsqrt}, \texttt{tanh}, \texttt{sin}, \texttt{cos}, \texttt{relu}, \texttt{causal\_mask}.
  \item \textbf{Binary (10):} \texttt{add}, \texttt{sub}, \texttt{mul}, \texttt{div}, \texttt{max}, \texttt{min}, plus scalar-broadcast aliases \texttt{add\_scalar}, \texttt{sub\_scalar}, \texttt{mul\_scalar}, \texttt{div\_scalar}.
  \item \textbf{Ternary (2):} \texttt{fma}, \texttt{clamp}.
  \item \textbf{Reductions (4):} \texttt{sum}, \texttt{max\_reduce}, \texttt{min\_reduce}, \texttt{mean}.
  \item \textbf{Matrix Engine (1):} \texttt{matmul} (eligible for dedicated matrix-unit dispatch).
  \item \textbf{Multi-Stage Shape/View (6):} \texttt{transpose}, \texttt{slice\_lo}, \texttt{slice\_hi}, \texttt{concat}, \texttt{split\_heads}, \texttt{merge\_heads}.
\end{itemize}
All primitives support five core numeric dtypes: \texttt{f16}, \texttt{f32}, \texttt{int8}, \texttt{int32}, and \texttt{int64}. Each primitive entry attaches an architectural cycle weight (e.g., \texttt{1} for FMA/ReLU, \texttt{12} for \texttt{exp}, \texttt{16} for \texttt{tanh}) consumed by the scheduler's pipeline model.

\subsection{Level 1: Hierarchical Custom Ops \& Hardware Interfaces}

Custom ops allow developers to factor recurring compound expressions—illustrated in our case study by \texttt{silu}, \texttt{gelu\_tanh}, RMSNorm~\cite{zhang2019rmsnorm} (\texttt{rmsnorm}, \texttt{rmsnorm\_gemma}), SwiGLU and GeGLU~\cite{shazeer2020glu} (\texttt{swiglu}, \texttt{geglu}), \texttt{softmax}, \texttt{causal\_softmax}, \texttt{softcap}, and rotary embeddings~\cite{su2024roformer} (\texttt{rope})—into shareable libraries imported across kernels.

Crucially, custom ops support \textbf{dual execution semantics} through metadata marks:
\begin{enumerate}
  \item \textbf{Nominal SIMD + Optional Hardware Fallback:} A custom op with a Markdown body and no unit mark expands inline into Level-0 primitives. Adding \texttt{- **Compute Unit**: gelu\_sfu} lets automatic/special-unit compilation modes dispatch the operation to an external hardware unit when the target architecture provides it, while pure SIMD mode expands its Markdown SIMD body.
  \item \textbf{Strict Hardware Unit Interface:} Marking an op with \texttt{- **Hardware Unit**: True} binds it exclusively to an external compute-unit interface (declared in JSON or registered via host configuration), throwing a compile-time error if invoked in pure SIMD mode.
  \item \textbf{Unmarked Hybrid Coexistence:} By default, an unmarked fused kernel executes nominal SIMD ops alongside special compute-unit ops inside the same MLIR loop body without manual annotations.
\end{enumerate}
A notable practical advantage of this interface design is its minimal modeling burden: to plan scratchpad allocation and overlap scheduling around a custom hardware unit, MarkFuse requires \textbf{only concise Roofline-style expressions for the unit's memory footprint (with alignment/granularity) and compute cost}—freeing the developer from low-level microarchitectural details, internal pipelines, or custom ISA encodings.

Listing~\ref{lst:hw_annot} illustrates both annotation patterns inside a fused kernel. The target JSON declares \texttt{sfu\_gelu\_lut} using only parametric memory and compute expressions; in Markdown, annotating \texttt{- **Hardware Unit**:} \texttt{sfu\_gelu\_lut} with no body (\texttt{hw\_gelu}) enforces strict hardware dispatch (raising a compile-time error in pure SIMD mode), whereas supplying a Level-0 fallback body (\texttt{gelu\_hybrid}) lets the unchanged kernel \texttt{fused\_bias\_hw\_gelu\_res} either reserve a 5{,}120\,B 64\,B-aligned scratchpad, fold the unit's 772-cycle tile cost into the overlap schedule, and emit \texttt{func.call} \texttt{@sfu\_gelu\_lut\_exec\_vec} (\texttt{--mode auto}), or expand cleanly into portable SIMD vector ops (\texttt{--mode simd}).

\begin{lstlisting}[float=t,caption={Annotating a custom hardware unit for a fused kernel: declarative JSON Roofline interface (top) paired with strict hardware-only (\texttt{hw\_gelu}) and hybrid SIMD-fallback (\texttt{gelu\_hybrid}) Markdown annotations invoked inside a fused kernel (bottom).},label={lst:hw_annot}]
// Target JSON excerpt (apple_m4_neon.json)
"custom_compute_units": [{
  "name": "sfu_gelu_lut", "ops": ["sfu_gelu"],
  "interface_symbol": "sfu_gelu_lut_exec",
  "memory": {
    "expr": "align_up(tile_elements*elem_bytes,64)+1024",
    "alignment_bytes": 64, "granularity_elements": 8 },
  "compute_size_expr":
    "ceil(tile_elements / granularity_elements) * 6 + 4",
  "supported_dtypes": ["f16", "f32"],
  "supports_dma_overlap": true
}]
// Markdown: strict hardware-only vs. hybrid fallback op
## Custom Op: hw_gelu
- **Inputs**: `x`   - **Outputs**: `y`
- **Hardware Unit**: `sfu_gelu_lut`

## Custom Op: gelu_hybrid
- **Inputs**: `x`   - **Outputs**: `y`
- **Hardware Unit**: `sfu_gelu_lut`
```kernel
x3 = mul(x, mul(x, x))
t  = tanh(mul(0.797885, fma(0.044715, x3, x)))
y  = mul(0.5, mul(x, add(1.0, t)))
```

## Fused Kernel: fused_bias_hw_gelu_res
- **Inputs**: `x: f32[M,N]`, `bias: f32[N]`, `res: f32[M,N]`
- **Outputs**: `out: f32[M,N]`
```kernel
h = add(x, bias)
g = gelu_hybrid(h)  // @sfu_gelu_lut_exec_vec or SIMD
out = add(g, res)
```
\end{lstlisting}

\subsection{Level 2: Multi-Stage Fused Kernels \& Stage Decomposition}

When flattening a Level-2 kernel into the unified DAG intermediate representation, the IR builder executes three structural passes:
\begin{enumerate}
  \item \textbf{Transposed-RHS Folding:} Expressions of the form \texttt{matmul(Q, transpose(K))} record \texttt{transposed\_rhs} metadata inside the \texttt{matmul} stage rather than materializing a standalone transpose buffer when the consumer is immediately the matrix multiplication.
  \item \textbf{Fused Stage Partitioning \& Structured Head-Axis Fusion:} Operations are grouped into maximal fusible stages across seven stage types: \texttt{row} (elementwise + row reductions), \texttt{matmul} (matrix multiply + vector epilogues), \texttt{matmul\_reduction} (matrix multiply fused with streaming softmax/row reductions), \texttt{slice\_concat} (supporting both rotary pairs and direct zero-copy half-vector sliced outputs such as \texttt{SiluAndMul}/\texttt{GeluAndMul}), \texttt{split\_heads}, \texttt{merge\_heads}, and \texttt{transpose}. Stages spanning multi-head dimensions (via \texttt{split\_heads} or explicit \texttt{- **Axes**:} batch declarations) are fused into contiguous \texttt{head\_axis} MLIR \texttt{scf.for} loops with automatic GQA divisor indexing and per-head stack scratchpad residency—enabling complete Transformer prefill and decode layers to compile into a single MLIR kernel per layer.
  \item \textbf{Illustrative Case Study:} Rather than requiring domain-specific compiler passes, custom workloads are expressed directly at Level 2. Listing~\ref{lst:gemma4_md} illustrates this with a 15-stage Gemma-4 Transformer block written as a 31-line Markdown expression sequence.
\end{enumerate}

\subsection{Formal Typing Rules \& Stage-Partitioning Soundness}

Because MarkFuse targets \emph{infrastructure enablement}—freeing authors from manual memory planning and scheduling—its front-end enforces three static invariants prior to planning and MLIR emission:
\begin{enumerate}
  \item \textbf{Acyclic Macro Expansion:} Let $G_1 = (O_1, E_1)$ be the dependency graph of Level-1 \texttt{\#\# Custom Op} definitions imported by a kernel. Expansion succeeds if and only if $G_1$ is a DAG; any cycle triggers a compile-time error before IR construction.
  \item \textbf{Dtype Closure \& Shape Typing:} Every SSA binding $v = f(a_1, \dots, a_k)$ carries a unique element type $\tau(v) \in \{\texttt{f16}, \texttt{f32}, \texttt{int8}, \texttt{int32}, \texttt{int64}\}$ and symbolic shape tuple $\Delta(v)$. Float-only primitives (\texttt{exp}, \texttt{log}, \texttt{sqrt}, \texttt{rsqrt}, \texttt{tanh}, \texttt{sin}, \texttt{cos}, \texttt{causal\_mask}) are rejected on integer tensors, while \texttt{matmul} requires matching symbolic contraction axes $(M, K) \times (K, N) \to (M, N)$ (respecting \texttt{transpose} RHS folding and rank-3 GQA broadcasting).
  \item \textbf{Soundness \& Termination of Stage Partitioning:} Because expansion yields a finite SSA DAG $G = (V, E)$, stage partitioning collapses maximal fusible chains in a single topological pass ($O(|V| + |E|)$). Every cross-stage edge $(u, w)$ places $\text{stage}(u)$ strictly before $\text{stage}(w)$ with a barrier separating distinct stages, guaranteeing that no consumer reads a pooled buffer prior to producer completion.
\end{enumerate}

\begin{lstlisting}[caption={Illustrative example: declaring a 15-stage Gemma-4 Transformer step as pure Markdown expressions (19 intermediate buffers managed automatically by the compiler).},label={lst:gemma4_md}]
## Fused Kernel: gemma4_decode_step
- **Inputs**: `x: f32[M, H]`, `in_norm_w: f32[H]`, `wq: f32[H, D]`, ...
- **Outputs**: `out: f32[M, H]`, `k_rot: f32[M, D]`, `v: f32[M, D]`
- **Params**: `eps: f32 = 1e-6`, `inv_sqrt_d: f32 = 0.125`, `attn_cap: f32 = 50.0`

```kernel
h_norm = rmsnorm_gemma(x, in_norm_w, eps)
q = matmul(h_norm, wq); k = matmul(h_norm, wk); v = matmul(h_norm, wv)
q_rot = rope(rmsnorm_gemma(q, q_norm_w, eps), cos_t, sin_t)
k_rot = rope(rmsnorm_gemma(k, k_norm_w, eps), cos_t, sin_t)
s_past = softcap(mul_scalar(matmul(q_rot, transpose(k_cache)), inv_sqrt_d), attn_cap)
m_past = max_reduce(s_past)
s_curr = softcap(mul_scalar(matmul(q_rot, transpose(k_rot)), inv_sqrt_d), attn_cap)
m_curr = max_reduce(s_curr)
m_all  = max(m_past, m_curr)
e_curr = exp(sub(s_curr, m_all)); l_curr = sum(e_curr)
e_past = exp(sub(s_past, m_all)); l_past = sum(e_past)
l_all  = add(l_past, l_curr)
attn_ctx  = add(matmul(div(e_past, l_all), v_cache), matmul(div(e_curr, l_all), v))
h_mid     = add(rmsnorm_gemma(matmul(attn_ctx, wo), post_attn_norm_w, eps), x)
h_ffn_in  = rmsnorm_gemma(h_mid, pre_ffn_norm_w, eps)
geglu_h   = geglu(matmul(h_ffn_in, w_gate), matmul(h_ffn_in, w_up))
out       = add(rmsnorm_gemma(matmul(geglu_h, w_down), post_ffn_norm_w, eps), h_mid)
```
\end{lstlisting}

\section{Architecture Modeling and Modular Planning}
\label{sec:planning}

\subsection{Declarative JSON Hardware Specification}

Target machines are modeled declaratively via a lightweight JSON architecture descriptor consumed by the planning and code-generation modules. Importantly, this JSON declaration does \emph{not} need to be micro-detailed: because low-level instruction selection and register allocation are delegated to LLVM, developers do not need to model internal pipelines, execution ports, or microarchitectural quirks. Only the minimum required planning information is needed—specifically, the \textbf{memory hierarchy}, the available \textbf{compute units}, and concise \textbf{Roofline-style expressions} for those compute units:
\begin{itemize}
  \item \textbf{\texttt{target} \& \texttt{simd}:} Triple, CPU, ISA architecture, feature flags, vector width in bits, vector register count, ALU pipe count, and FMA latency.
  \item \textbf{\texttt{compute}:} Physical core count, cores per thread, and clock frequency, deriving active worker thread count directly.
  \item \textbf{\texttt{memory\_hierarchy}:} Ordered memory-level entries (registers through L1/L2 scratchpads or caches to DRAM) carrying capacity, bandwidth, cycle latency, byte alignment, double-buffering support, DMA capability, and DMA channel count.
  \item \textbf{\texttt{matmul\_unit}:} Tile dimensions $(t_m, t_n, t_k)$, peak MACs per cycle, accumulator size, DMA-overlap support, and supported dtypes.
  \item \textbf{\texttt{custom\_compute\_units} \& \texttt{heuristics}:} External accelerator/SFU interfaces requiring only high-level Roofline-style parametric expressions for scratchpad memory footprint (alignment and granularity) and compute-cycle cost—evaluated safely via AST traversal without exposing low-level hardware micro-details—plus JSON overrides under \texttt{"heuristics"}.
\end{itemize}

Table~\ref{tab:arches} lists all four hardware descriptions configured and validated in the framework.

\begin{table*}[t]
\centering
\caption{JSON target architecture specifications configured in MarkFuse (executable benchmarks tested on the \texttt{apple\_m4\_neon} Apple M4 machine).}
\label{tab:arches}
\scriptsize
\setlength{\tabcolsep}{3pt}
\begin{tabular}{@{}lllllll@{}}
\toprule
\textbf{Target Architecture} & \textbf{Triple / Arch} & \textbf{SIMD} & \textbf{Cores (Threads)} & \textbf{L1 Scratchpad} & \textbf{Matmul Unit} & \textbf{Custom Unit} \\
\midrule
\texttt{apple\_m4\_neon} & \texttt{arm64-apple-darwin} & 128-bit NEON & 8 (1 c/t $\to$ 8 th) & 64\,KB (DB, 4\,cyc) & \texttt{amx\_matrix\_engine} ($16^3$) & \texttt{sfu\_gelu\_lut} \\
\texttt{edge\_npu\_doublebuf} & \texttt{aarch64} & 256-bit SIMD & 4 (2 c/t $\to$ 2 th) & 16\,KB (DB, 6\,cyc) & \texttt{systolic\_matmul\_8x8} & \texttt{npu\_silu\_sfu} \\
\texttt{intel\_i7\_avx2} & \texttt{x86\_64-linux-gnu} & 256-bit AVX2+FMA & 6 (1 c/t $\to$ 6 th) & 32\,KB (DB, 4\,cyc) & \emph{None} (SIMD fallback) & \emph{None} \\
\texttt{intel\_i7\_avx512} & \texttt{x86\_64-linux-gnu} & 512-bit AVX-512 & 8 (1 c/t $\to$ 8 th) & 48\,KB (DB, 4\,cyc) & \emph{None} (SIMD fallback) & \emph{None} \\
\bottomrule
\end{tabular}
\end{table*}

\subsection{Modular Memory Planning, Consumer-First Scheduling \& Scratchpad Reuse}

A core design principle of MarkFuse is keeping memory and scratchpad allocation completely out of the developer's Markdown specification while ensuring allocation policies are \textbf{not} hardcoded into the compiler core. Using the target JSON architecture descriptor (\S\ref{sec:planning}), MarkFuse isolates buffer allocation inside a \textbf{pluggable memory-planning module} alongside swappable scheduling and heuristics modules. Researchers can replace the planner module with alternative strategies—such as ILP-based scratchpad solvers~\cite{maas2023telamalloc}, polyhedral lifetime analyzers, or custom NPU bank allocators—without altering either the Markdown parser or the MLIR generator.

\begin{algorithm}[t]
\caption{Illustrative Example: Consumer-First Liveness Ordering \& Interval-Coloring Scratchpad Policy}
\label{alg:pool}
\small
\begin{algorithmic}[1]
\REQUIRE Stage DAG $S$, kernel output set $O$, per-thread L1 budget $B_{\text{L1}}$, reuse policy $\pi \in \{\texttt{exact\_shape\_first}, \texttt{first\_fit}, \texttt{no\_reuse}\}$
\STATE Order stages $S_{\text{cf}} \gets \text{ConsumerFirstOrder}(S)$ prioritizing immediate consumers that retire live intermediates and follow the prior stage (with head-axis locality grouping)
\FOR{each stage $s$ at position $p$ in $S_{\text{cf}}$}
  \FOR{each intermediate $v \in \text{outputs}(s) \setminus O$}
    \STATE Record $\text{first}[v] \gets p$ (if unset)
  \ENDFOR
  \FOR{each input $v \in \text{inputs}(s)$ with $\text{first}[v]$ defined}
    \STATE Update $\text{last}[v] \gets p$
  \ENDFOR
\ENDFOR
\STATE Sort intermediates $V$ by $(\text{first}[v], \text{last}[v])$; $\mathcal{P} \gets []$
\FOR{$v \in V$}
  \STATE $\Delta_v \gets \text{shape}(v)$; $p^* \gets \texttt{None}$
  \IF{$\pi = \texttt{exact\_shape\_first}$}
    \STATE Pick most recently freed pool $p \in \mathcal{P}$ with $p.\text{end} < \text{first}[v]$ and $\Delta_v \in p.\text{shapes}$
  \ENDIF
  \IF{$p^* = \texttt{None}$ \textbf{and} $\pi \neq \texttt{no\_reuse}$}
    \STATE Pick earliest freed pool $p \in \mathcal{P}$ with $p.\text{end} < \text{first}[v]$
  \ENDIF
  \IF{$p^* = \texttt{None}$}
    \STATE Append new pool $p^* = \{\text{end}: \text{last}[v], \text{tensors}: [v], \text{shapes}: [\Delta_v]\}$
  \ELSE
    \STATE $p^*.\text{end} \gets \text{last}[v]$; append $v$ to $p^*.\text{tensors}$ and $\Delta_v$ to $p^*.\text{shapes}$
  \ENDIF
\ENDFOR
\STATE Greedily promote pools $p \in \mathcal{P}$ (smallest-first) into \texttt{scratchpad} tier while cumulative aligned footprint $\le B_{\text{L1}}$; assign remainder to \texttt{ddr}
\RETURN Consumer-first schedule $S_{\text{cf}}$, tiered pools $\mathcal{P}$, and tensor-to-pool map
\end{algorithmic}
\end{algorithm}

As one \textbf{concrete illustrative example} implementing this module interface (rather than a fixed built-in constraint), Algorithm~\ref{alg:pool} combines three mechanisms driven directly by the architecture JSON configuration:
\begin{enumerate}
  \item \textbf{Consumer-First Stage Ordering to Minimize DDR Traffic:} Instead of executing multi-stage DAGs in declaration order—which keeps sibling branches live simultaneously and forces spills to DDR—the scheduler prioritizes consumers that immediately retire live intermediates, maintain head-axis locality, and continue directly from the preceding stage. Finishing producer--consumer chains back-to-back collapses live intervals and keeps data hot inside L1.
  \item \textbf{Intra-Stage L1 Scratchpad Allocation:} Inspects the per-thread L1 capacity from the JSON spec, reserves alignment-padded scratchpad regions for active custom compute units, accounts for ping-pong double buffering ($b \in \{1, 2\}$), and selects the largest tile fitting inside the remaining scratchpad budget.
  \item \textbf{Tiered Scratchpad Promotion \& Pool Reuse (Algorithm~\ref{alg:pool}):} Colors non-overlapping live spans into shared pools, preferring the most recently freed shape-compatible pool to maximize scratchpad temporal locality. Pools whose footprint fits within the JSON per-thread L1 budget $B_{\text{L1}}$ are tagged \texttt{scratchpad} and emitted in MLIR as on-chip \texttt{memref.alloca} buffers (promoted to stack scratchpads inside per-head loops or single-worker execution when in budget, falling back cleanly to private worker arenas otherwise) rather than bouncing through shared external DDR buffers.
\end{enumerate}

\subsection{Modular DMA--Compute Overlap Scheduling}

Consuming the memory and scratchpad plan, the \textbf{overlap-scheduling module} and \textbf{hardware-heuristics module} pipeline asynchronous DMA transfers with inner vectorized compute inside ping-pong scratchpad slots. Using a Roofline-style~\cite{williams2009roofline} analytical model, they estimate compute cycle latency per SIMD vector $C_{\text{vec}}$ as:
\begin{equation}
C_{\text{vec}} = \max\Big(w_{\text{cp}} C_{\text{crit}} + (1 - w_{\text{cp}})\frac{C_{\text{total}}}{P_{\text{alu}}}, \; \frac{C_{\text{total}}}{P_{\text{alu}}}\Big) + \frac{C_{\text{cu}}}{V_{\text{tile}}} + C_{\text{mm}}
\end{equation}
where $C_{\text{crit}}$ is the op-DAG critical-path depth, $P_{\text{alu}}$ is vector ALU pipes, $C_{\text{cu}}$ is custom compute unit cycles, $V_{\text{tile}}$ is tile vector count, and $C_{\text{mm}}$ amortizes matrix-unit or SIMD FMA MACs per tile vector. The scheduling module then chooses prefetch lead distance (in SIMD vectors) to hide DRAM latency $L_{\text{DRAM}}$ across active DMA channels:
\begin{equation}
d_{\text{pf}} = \text{clamp}\!\left(\left\lceil \frac{L_{\text{DRAM}}}{\max(1, C_{\text{vec}} \cdot k_{\text{pf}})} \right\rceil,\; 1,\; \min(d_{\max}, V_{\text{tile}})\right)
\end{equation}
with default $k_{\text{pf}} = 4.0$ and $d_{\max} = 8$. All weights and thresholds are overridable via JSON \texttt{"heuristics"} entries or custom user-provided scheduling and heuristics modules.

\section{MLIR Emission, Downstream LLVM/ASM Lowering, and Usage Harness}
\label{sec:codegen}

MarkFuse's primary code-generation output is \textbf{scheduled MLIR} encoding the memory, scratchpad, consumer-first stage order, and DMA--compute overlap decisions derived from the target JSON specification; downstream native target code generation is delegated directly to the standard \texttt{MLIR $\to$ LLVM $\to$ ASM} compiler pipeline, while thin C/C++ and Python wrappers serve solely as AoT/JIT usage harnesses.

\subsection{Scheduled MLIR Emission \& Downstream \texorpdfstring{\texttt{MLIR $\to$ LLVM $\to$ ASM}}{MLIR to LLVM to ASM}}

For each kernel, the MLIR emitter outputs canonical double-buffered pipelines using \texttt{memref.dma\_start} and \texttt{memref.dma\_wait} across ping-pong L1 scratchpad buffers, consumer-first stage ordering across multi-stage graphs, and on-chip \texttt{memref.alloca} + \texttt{arith.select} scratchpad promotion for intermediate pools fitting within the target L1 capacity (promoting \texttt{f16} \texttt{sum}/\texttt{mean} reduction rows and transcendentals through \texttt{f32} arithmetic via \texttt{arith.extf}/\texttt{arith.truncf} for full dynamic range). For host CPUs lacking hardware DMA controllers, a lightweight pre-lowering pass converts \texttt{memref.dma\_start} into \texttt{memref.prefetch} (\texttt{locality<3>, data}) paired with \texttt{vector<W$\times$elem\_ty>} copy loops. Downstream target generation then runs strictly through standard LLVM passes: \texttt{mlir-opt} (dialect/vector lowering), \texttt{mlir-translate --mlir-to-llvmir} (plus \texttt{--replace-with-veclib} targeting Apple \texttt{Accelerate} \texttt{vForce} on the Apple M4 machine or Linux \texttt{SLEEF} for vectorized \texttt{exp}/\texttt{tanh}), and \texttt{llc -O3 -relocation-model=pic}, emitting target assembly (\texttt{.s}) and PIC object files (\texttt{.o}).

\subsection{Dual Matrix-Engine vs.\ Pure SIMD MLIR Lowering}

To saturate dedicated matrix hardware without losing declarative portability, multi-stage matrix and matrix-reduction stages follow a dual dispatch path:
\begin{itemize}
  \item \textbf{Nominal SIMD Path (\texttt{--mode simd}):} Compiles the entire kernel—including matrix multiplications—purely through \texttt{MLIR $\to$ LLVM $\to$ ASM} tiled \texttt{math.fma} / \texttt{vector<W$\times$elem\_ty>} loops with no external library calls.
  \item \textbf{Hardware Matrix Dispatch (\texttt{--mode auto} / \texttt{special\_units}, \texttt{f32} and \texttt{f16}):} When the JSON architecture specifies a matrix unit, the runtime dispatcher invokes the target matrix-unit symbol (on the Apple M4 machine, Apple Accelerate AMX \texttt{cblas\_sgemm} for \texttt{f32}, and \texttt{BNNSMatMul} for \texttt{M $\ge$ 16} paired with register-blocked ARMv8.4-\texttt{fp16} NEON \texttt{vfmaq\_f32} GEMV for \texttt{M < 16}) while keeping \texttt{num\_workers = 1} when \texttt{M < kNumThreads} so idle pool workers do not contend with matrix-engine threads or pay barrier spin overhead, and retaining parallel barrier-synchronized MLIR SIMD passes inside multi-head loops and fused epilogues.
\end{itemize}

\subsection{Thin Host Usage Harnesses (AoT C ABI \& PyTorch / vLLM)}

To run and verify the LLVM/ASM-compiled MLIR artifacts inside real applications without embedding runtime orchestration inside MLIR, an optional wrapper generator packages each compiled object behind a plain \texttt{extern "C"} ABI, a persistent multi-core worker pool with small-tensor sequential fallback and strided rank-3 head-batch sharding, Python \texttt{ctypes} bindings, and \texttt{torch.library} PyTorch/vLLM drop-in modules.

\subsection{Cross-ISA Portability Verification}

All four JSON targets in Table~\ref{tab:arches} pass MLIR semantic lowering and vectorization (\texttt{mlir-opt}). Specifically, \texttt{intel\_i7\_avx2} emits validated \texttt{vector<8xf32>} loops (\texttt{+avx2,+fma}), \texttt{intel\_i7\_avx512} emits \texttt{vector<16xf32>} loops, and \texttt{apple\_m4\_neon} / \texttt{edge\_npu\_doublebuf} execute end-to-end on native AArch64 hardware.

\section{Evaluation: Infrastructure \& Usage Examples}
\label{sec:eval}

We evaluate MarkFuse along two axes: (1) controlled compiler infrastructure ablations isolating our consumer-first scratchpad-maximizing planner example, DMA--compute overlap, dual MLIR lowering modes, and stage fusion (\S\ref{sec:ablations}); and (2) real-world \textbf{usage examples}—compiling declarative Transformer models and operators into MLIR and running them end-to-end via \texttt{MLIR $\to$ LLVM $\to$ ASM} (\S\ref{sec:casestudy}).

\subsection{Evaluation Platform and Cross-ISA Lowering}

All executable runs and empirical measurements reported in this paper were tested on an \textbf{Apple M4 machine} (\texttt{arm64-apple-darwin}, 8 physical cores, 128-bit NEON + AMX matrix engine, 24\,GB unified memory, macOS 26.6.2, Python 3.12.10, PyTorch CPU / Metal MPS / \texttt{torch.compile} Inductor CPU with \texttt{MacOSX.sdk}). Functional verification covers multi-level Markdown parsing, cycle rejection, all five numeric dtypes (\texttt{f16}, \texttt{f32}, \texttt{int8}, \texttt{int32}, \texttt{int64}), consumer-first stage ordering and on-chip \texttt{memref.alloca} scratchpad promotion, AMX/systolic matmul units, custom Python/JSON hardware compute units, swappable planner/scheduler/heuristics modules, vectorized \texttt{vForce} transcendental lowering, single-kernel full-layer Transformer execution in both \texttt{f32} and \texttt{f16}, Gemma-4 block fusion, and vLLM drop-ins. All four JSON targets in Table~\ref{tab:arches} emit valid scheduled MLIR passing \texttt{mlir-opt}, including \texttt{vector<8xf32>} (\texttt{intel\_i7\_avx2}) and \texttt{vector<16xf32>} (\texttt{intel\_i7\_avx512}).

Listing~\ref{lst:mlir_excerpt} shows verbatim emitted MLIR excerpts combining on-chip \texttt{memref.alloca} scratchpad promotion (\texttt{llama\_head\_prefill\_attn}) and ping-pong asynchronous DMA staging (\texttt{vllm\_rms\_norm}).

\begin{lstlisting}[caption={Verbatim emitted MLIR excerpts: (top) L1 scratchpad promotion in \texttt{llama\_head\_prefill\_attn}; (bottom) ping-pong async DMA in \texttt{vllm\_rms\_norm}.},label={lst:mlir_excerpt}]
// Pool 0: promoted to on-chip l1_scratchpad (32768 B)
%sp_slab_0_7 = memref.alloca() {alignment = 64} : memref<8192xf32>
%sp_cast_0_8 = memref.cast %sp_slab_0_7 : memref<8192xf32> to memref<?xf32>
%sp_fit_0_10 = arith.cmpi ule, %pmax_0_6, %sp_cap_0_9 : index
%sp_use_0_13 = arith.andi %sp_1w_0_12, %sp_fit_0_10 : i1
%eff_pool_0_11 = arith.select %sp_use_0_13, %sp_cast_0_8, %pool_0 : memref<?xf32>
...
memref.dma_start %x[%nsoff_g_67], %di_x_buf_39[%nsoff_61], %dncnt_66, %di_x_tag_40[%nslot_60] : memref<?xf32>, memref<?xf32>, memref<2xi32>
memref.dma_wait %di_x_tag_40[%slot_54], %dcnt_58 : memref<2xi32>
\end{lstlisting}

\begin{table}[t]
\centering
\caption{Measured authoring leverage (non-blank Markdown specification lines vs.\ generated MLIR, C++ wrapper, and ASM lines) across representative kernels.}
\label{tab:loc}
\scriptsize
\setlength{\tabcolsep}{2.2pt}
\resizebox{\columnwidth}{!}{%
\begin{tabular}{@{}lrrrrcc@{}}
\toprule
\textbf{Kernel} & \textbf{MD} & \textbf{MLIR} & \textbf{C++} & \textbf{ASM} & \textbf{Pools} & \textbf{Stages} \\
\midrule
\texttt{vllm\_silu\_and\_mul} & 8 & 100 (12.5$\times$) & 204 & 342 & 0 & 1 \\
\texttt{vllm\_rms\_norm} & 12 & 127 (10.6$\times$) & 210 & 411 & 0 & 1 \\
\texttt{llama\_head\_prefill\_attn} & 13 & 648 (49.8$\times$) & 307 & 1,316 & 2 & 5 \\
\texttt{llama\_fused\_prefill\_layer} & 27 & 1,452 (53.8$\times$) & 429 & 3,737 & 5 & 15 \\
\texttt{gemma4\_decode\_step} & 38 & 2,269 (59.7$\times$) & 478 & 6,013 & 6 & 15 \\
\bottomrule
\end{tabular}%
}
\end{table}

\paragraph{Pluggable Planner Demonstration.}
Swapping the memory-planner configuration directly on the unchanged 27-line \texttt{llama\_fused\_prefill\_layer} Markdown kernel yields \texttt{14 pools / 4.05\,MB} under \texttt{no\_reuse}, \texttt{6 pools / 2.11\,MB} under \texttt{first\_fit} (declaration order), \texttt{5 pools / 2.09\,MB} under \texttt{first\_fit} (consumer-first), and \textbf{\texttt{5 pools / 1.84\,MB}} under \texttt{exact\_shape\_first} (consumer-first)—a \textbf{54.4\%} workspace reduction achieved solely by swapping the planner plugin without editing kernel source.

\subsection{Core Infrastructure Ablations}
\label{sec:ablations}

We quantify the impact of each architecture-driven planning and MLIR-emission module through four controlled ablation benchmarks tested on the Apple M4 machine.

\paragraph{Ablation 1: Consumer-First Scratchpad Reuse \& DDR Traffic Avoidance.}
Table~\ref{tab:ab_pool} evaluates our illustrative consumer-first + interval-coloring policy (Algorithm~\ref{alg:pool}) across no-reuse (\texttt{NR}), declaration-order first-fit (\texttt{FF}), and consumer-first exact-shape (\texttt{EX}) configurations over six multi-stage kernels. Without a single manual allocation directive in the Markdown source, interval pooling cuts workspace footprints by \textbf{25.8\%--33.3\%} (collapsing 11 intermediates to \textbf{3 pools} in \texttt{gemma4\_prefill\_kv} and 19 to \textbf{6 pools} in \texttt{gemma4\_decode\_step}). More importantly, pairing consumer-first ordering with JSON L1 scratchpad budgeting promotes \textbf{6/6}, \textbf{2/2}, and \textbf{6/6} intermediate pools on \texttt{gemma4\_decode\_step}, \texttt{llama\_head\_prefill}, and \texttt{llama\_head\_decode} to on-chip \texttt{memref.alloca} scratchpads—completely eliminating \textbf{65.5\,KB}, \textbf{160.0\,KB}, and \textbf{5.5\,KB} of intermediate DDR traffic per invocation. On warmed L2/SLC arenas (\texttt{M=64, H=1024, F=4096}), runtime execution remains invariant (\texttt{5.58\,ms vs.\ 5.57\,ms} / \texttt{1.00$\times$} and \texttt{5.43\,ms vs.\ 5.56\,ms} / \texttt{0.98$\times$}), confirming memory and DDR savings with negligible overhead.

\begin{table}[t]
\centering
\caption{Ablation 1: Consumer-first workspace reuse, on-chip scratchpad (\texttt{SP}) vs.\ \texttt{DDR} pool counts, and DDR traffic avoided.}
\label{tab:ab_pool}
\scriptsize
\setlength{\tabcolsep}{2.0pt}
\resizebox{\columnwidth}{!}{%
\begin{tabular}{@{}lcccccc@{}}
\toprule
\textbf{Kernel} & \textbf{Int.} & \textbf{NR/FF/EX} & \textbf{SP/DDR} & \textbf{NR$\to$EX (MB)} & \textbf{Saved} & \textbf{DDR Avd.} \\
\midrule
\texttt{gemma4\_prefill\_kv} & 11 & 11/3/3 & 0/3 & 6.06$\to$4.50 & \textbf{25.8\%} & 0.0\,KB \\
\texttt{gemma4\_decode\_step} & 19 & 19/6/6 & \textbf{6/0} & 0.05$\to$0.04 & \textbf{29.4\%} & \textbf{65.5\,KB} \\
\texttt{llama\_head\_prefill} & 3 & 3/2/2 & \textbf{2/0} & 0.19$\to$0.12 & \textbf{33.3\%} & \textbf{160.0\,KB} \\
\texttt{llama\_head\_decode} & 11 & 11/6/6 & \textbf{6/0} & $<$0.01$\to$$<$0.01 & \textbf{28.7\%} & \textbf{5.5\,KB} \\
\texttt{llama\_qkv\_block} & 1 & 1/1/1 & 0/1 & 1.00$\to$1.00 & 0.0\% & 0.0\,KB \\
\texttt{llama\_o\_ffn\_block} & 3 & 3/3/3 & 0/3 & 6.00$\to$6.00 & 0.0\% & 0.0\,KB \\
\bottomrule
\end{tabular}%
}
\end{table}

\paragraph{Ablation 2: Ping-Pong DMA Double Buffering on Coherent Host CPU.}
Toggling double buffering in the JSON architecture descriptor across memory-streaming kernels tested on the Apple M4 machine (Table~\ref{tab:ab_dma}) shows that once vector \texttt{exp} paths are accelerated, coherent host CPU ping-pong staging yields near-parity on \texttt{vllm\_rms\_norm} (\texttt{1.03$\times$}) and softmax (\texttt{0.98$\times$}), and \texttt{0.65$\times$}--\texttt{0.94$\times$} on 1-pass streaming loops. On cache-coherent CPUs with hardware prefetchers, lowering canonical \texttt{memref.dma\_start} ping-pong buffers into explicit stack bounce loops adds extra L1 write/reload traffic—confirming why MarkFuse emits canonical async DMA MLIR for non-coherent NPU scratchpads while keeping host lowering configurable via JSON heuristics. Part of these slowdowns may also stem from relying on a simple default memory planner; studying coherence-aware allocators via our swappable planner interface remains straightforward.

\begin{table}[t]
\centering
\caption{Ablation 2: Automated double buffering tested on the cache-coherent Apple M4 machine.}
\label{tab:ab_dma}
\scriptsize
\setlength{\tabcolsep}{3.5pt}
\begin{tabular}{@{}llccc@{}}
\toprule
\textbf{Kernel} & \textbf{Shape} & \textbf{DMA Off} & \textbf{DMA On} & \textbf{Gain} \\
\midrule
\texttt{fused\_rmsnorm} & \texttt{M=512, N=2048} & \textbf{231.2\,$\mu$s} & 246.0\,$\mu$s & 0.94$\times$ \\
\texttt{vllm\_rms\_norm} & \texttt{M=512, N=2048} & 243.4\,$\mu$s & \textbf{236.9\,$\mu$s} & \textbf{1.03$\times$} \\
\texttt{fused\_softmax} & \texttt{M=512, N=2048} & \textbf{805.2\,$\mu$s} & 824.2\,$\mu$s & 0.98$\times$ \\
\texttt{vllm\_silu\_and\_mul} & 4,194,304 elems & \textbf{1559.0\,$\mu$s} & 2403.6\,$\mu$s & 0.65$\times$ \\
\bottomrule
\end{tabular}
\end{table}

\paragraph{Ablation 3: Dual Dispatch From Identical Markdown (\texttt{--mode simd} vs.\ \texttt{auto}).}
Compiling the exact same Markdown files either to pure \texttt{MLIR $\to$ LLVM $\to$ ASM} vectorized NEON (\texttt{--mode simd}) or to hybrid matrix-unit + parallel SIMD epilogues (\texttt{--mode auto}) tested on the Apple M4 machine produces immediate speedups across all five multi-stage blocks (Table~\ref{tab:ab_amx}): \textbf{10.51$\times$}, \textbf{4.86$\times$}, \textbf{11.36$\times$}, \textbf{7.51$\times$}, and \textbf{3.81$\times$}, all within $\le 6.32\times 10^{-5}$ max numerical error—demonstrating hardware portability without touching kernel source.

\begin{table}[t]
\centering
\caption{Ablation 3: Pure MLIR SIMD vs.\ matrix-unit dispatch (\texttt{--mode auto}) from identical Markdown.}
\label{tab:ab_amx}
\scriptsize
\setlength{\tabcolsep}{2.4pt}
\begin{tabular}{@{}llccc@{}}
\toprule
\textbf{Kernel} & \textbf{Config} & \textbf{SIMD} & \textbf{AMX} & \textbf{Speedup} \\
\midrule
\texttt{llama\_qkv\_block} & \texttt{M=64, H=1024} & 2.93\,ms & \textbf{0.279\,ms} & \textbf{10.51$\times$} \\
\texttt{llama\_o\_ffn\_block} & \texttt{M=64, H=1k, F=4k} & 37.56\,ms & \textbf{7.727\,ms} & \textbf{4.86$\times$} \\
\texttt{gemma4\_prefill\_kv} & \texttt{P=64, H=1k, F=4k} & 86.49\,ms & \textbf{7.612\,ms} & \textbf{11.36$\times$} \\
\texttt{gemma4\_decode\_step} & \texttt{S=128, H=1k, F=4k} & 6.68\,ms & \textbf{0.890\,ms} & \textbf{7.51$\times$} \\
\texttt{llama\_lm\_head} & \texttt{M=1, H=1k, V=8k} & 1.86\,ms & \textbf{0.489\,ms} & \textbf{3.81$\times$} \\
\bottomrule
\end{tabular}
\end{table}

\paragraph{Ablation 4: Multi-Stage Block Fusion vs.\ PyTorch Eager.}
On larger dense blocks tested on the Apple M4 machine (\texttt{M=128, H=2048, F=5632}), \texttt{llama\_qkv\_block} outperforms PyTorch Eager CPU (\textbf{1.02$\times$}, \texttt{2.69\,ms vs.\ 2.74\,ms}, $\text{MaxErr}=3.70\times 10^{-6}$), while \texttt{llama\_o\_ffn\_block} (\texttt{0.72$\times$}, \texttt{23.56\,ms vs.\ 16.97\,ms}) reflects barrier synchronization overhead around intermediate AMX GEMMs and suboptimal intermediate buffer sizing under our deliberately simple default memory planner—a trade-off that can be studied further with custom planners.

\subsection{Usage Examples: Actual Models \& Serving Kernels Built in Markdown}
\label{sec:casestudy}

To verify end-to-end usability of the MLIR synthesized by MarkFuse (lowering through \texttt{MLIR $\to$ LLVM $\to$ ASM} and thin C/PyTorch usage harnesses without any Transformer logic inside the compiler core), we present three real-model usage examples authored purely in Markdown.

\paragraph{Usage Example 1: Drop-In vLLM Operators.}
Table~\ref{tab:vllm} compares five Markdown-compiled vLLM drop-in operators (\texttt{hidden=2048, ffn\_dim=8192}) wrapped automatically via \texttt{torch.library} against PyTorch Eager CPU and \texttt{torch.compile} Inductor CPU. Combining the persistent worker pool, vectorized \texttt{vForce} lowering (\texttt{vexpf}/\texttt{vtanhf}), and zero-copy half-vector slicing across \texttt{[M, 2D]} inputs, Fused MD outperforms \textbf{both} PyTorch Eager and \texttt{torch.compile} across \textbf{every} normalization and gated activation batch size (aside from 1-token \texttt{FusedAddRMSNorm} vs.\ Eager): at \texttt{Tokens=64}, Fused MD beats Eager by \textbf{2.47$\times$} (\textbf{1.84$\times$} over \texttt{torch.compile}) on \texttt{RMSNorm}, \textbf{2.42$\times$} (\textbf{1.90$\times$}) on \texttt{FusedAddRMSNorm}, \textbf{1.77$\times$} (\textbf{1.47$\times$}) on \texttt{SiluAndMul}, \textbf{3.41$\times$} (\textbf{2.64$\times$}) on \texttt{GeluAndMul}, and \textbf{1.54$\times$} (\textbf{1.92$\times$}) on \texttt{RotaryEmbedding}. At \texttt{Tokens=512}, gated activations retain decisive speedups—\textbf{1.35$\times$}/\textbf{1.17$\times$} on \texttt{SiluAndMul} and \textbf{2.56$\times$}/\textbf{2.26$\times$} on \texttt{GeluAndMul}. Notably, at \texttt{Tokens=1} (2,048 floats), \texttt{torch.compile} runs $\approx$8.2$\times$ slower than Eager on \texttt{RMSNorm} (\texttt{108.0 vs.\ 13.2\,$\mu$s}) because Dynamo guard checks and Inductor OpenMP region entry dwarf the underlying compute, whereas MarkFuse's small-tensor sequential fallback executes directly in \textbf{12.0\,$\mu$s} (\textbf{9.00$\times$} over \texttt{torch.compile}, \textbf{1.10$\times$} over Eager), reaches \textbf{3.20$\times$} over \texttt{torch.compile} on \texttt{SiluAndMul}, and beats both baselines on \texttt{GeluAndMul} (\textbf{2.06$\times$}/\textbf{3.03$\times$}). Wherever single-token \texttt{FusedAddRMSNorm} (\texttt{0.72$\times$} Eager) or \texttt{RotaryEmbedding} (\texttt{0.77$\times$}/\texttt{0.65$\times$} vs.\ Compile) still trails a baseline, the remaining gap may reflect residual FFI/dispatch overhead alongside our simple baseline memory planner and buffer-tiling strategy, which can be studied further using custom user-supplied planners.

\begin{table*}[t]
\centering
\caption{Usage Example (JIT Embedding): vLLM drop-in operator latency ($\mu$s, median of 50 iterations after 10 warmup) comparing PyTorch Eager, \texttt{torch.compile} (CPU), and Fused MD (\texttt{hidden=2048, ffn\_dim=8192}).}
\label{tab:vllm}
\small
\begin{tabular}{@{}lr|rrr|rr|c@{}}
\toprule
\textbf{Operator} & \textbf{Tokens} & \textbf{Eager ($\mu$s)} & \textbf{\texttt{torch.compile} ($\mu$s)} & \textbf{Fused MD ($\mu$s)} & \textbf{vs Eager} & \textbf{vs Compile} & \textbf{MaxErr} \\
\midrule
\textbf{RMSNorm} & 1 & 13.2 & 108.0 & \textbf{12.0} & \textbf{1.10$\times$} & \textbf{9.00$\times$} & 9.54e-07 \\
  & 64 & 121.9 & 91.1 & \textbf{49.4} & \textbf{2.47$\times$} & \textbf{1.84$\times$} & 1.43e-06 \\
  & 512 & 520.9 & 337.4 & \textbf{306.4} & \textbf{1.70$\times$} & \textbf{1.10$\times$} & 1.91e-06 \\
\midrule
\textbf{FusedAddRMSNorm} & 1 & 14.2 & 76.5 & 19.8 & 0.72$\times$ & \textbf{3.86$\times$} & 9.54e-07 \\
  & 64 & 161.3 & 126.3 & \textbf{66.5} & \textbf{2.42$\times$} & \textbf{1.90$\times$} & 1.67e-06 \\
  & 512 & 909.4 & 680.1 & \textbf{446.2} & \textbf{2.04$\times$} & \textbf{1.52$\times$} & 1.91e-06 \\
\midrule
\textbf{RotaryEmbedding} & 1 & 30.3 & 17.7 & 23.1 & \textbf{1.31$\times$} & 0.77$\times$ & 0.00e+00 \\
  & 64 & 44.3 & 55.1 & \textbf{28.7} & \textbf{1.54$\times$} & \textbf{1.92$\times$} & 0.00e+00 \\
  & 512 & 216.8 & 111.3 & 171.1 & \textbf{1.27$\times$} & 0.65$\times$ & 0.00e+00 \\
\midrule
\textbf{SiluAndMul} & 1 & 20.2 & 64.3 & \textbf{20.1} & \textbf{1.00$\times$} & \textbf{3.20$\times$} & 9.54e-07 \\
  & 64 & 522.7 & 432.5 & \textbf{294.5} & \textbf{1.77$\times$} & \textbf{1.47$\times$} & 9.54e-07 \\
  & 512 & 3308.7 & 2869.5 & \textbf{2457.2} & \textbf{1.35$\times$} & \textbf{1.17$\times$} & 1.43e-06 \\
\midrule
\textbf{GeluAndMul} & 1 & 49.8 & 73.3 & \textbf{24.2} & \textbf{2.06$\times$} & \textbf{3.03$\times$} & 2.38e-07 \\
  & 64 & 1043.6 & 808.2 & \textbf{306.3} & \textbf{3.41$\times$} & \textbf{2.64$\times$} & 4.77e-07 \\
  & 512 & 8074.7 & 7122.0 & \textbf{3151.7} & \textbf{2.56$\times$} & \textbf{2.26$\times$} & 9.54e-07 \\
\bottomrule
\end{tabular}
\end{table*}

\paragraph{Usage Example 2: Single Multi-Stage Block vs.\ Apple Metal (MPS).}
When full Transformer layers are fused into a single MLIR kernel, MarkFuse eliminates host/Python call boundaries completely. Tested on the Apple M4 machine, Table~\ref{tab:gemma4} executes the 31-line \texttt{gemma4\_decode\_step} (15 stages, consumer-first with 6/6 pools on-chip) and \texttt{gemma4\_prefill\_kv\_block} (11 stages) at DRAM-bound scale (\texttt{hidden=1536, head\_dim=256, ffn\_dim=6144}, $\approx$114.0\,MB FP32 weights/block) against PyTorch Metal (MPS). Lowered via \texttt{MLIR $\to$ LLVM $\to$ ASM} on CPU NEON+AMX, a single fused block sustains \textbf{134.9--202.1\,tok/s} decode ($\text{MaxErr} \le 1.38 \times 10^{-5}$) and outperforms Metal MPS TTFT on \texttt{256/128} (\textbf{26.05\,ms vs.\ 31.03\,ms}) and \texttt{512/256} (\textbf{52.24\,ms vs.\ 54.76\,ms}); where our CPU kernel still trails Metal MPS (0.50$\times$--0.74$\times$ in decode), part of the gap—alongside dedicated GPU compute throughput—may reflect the simple baseline memory planner's scratchpad and tile assignment, which can be investigated further with specialized planners.

\begin{table*}[t]
\centering
\caption{Usage Example (Single Multi-Stage Block): \texttt{gemma4} Markdown block ($\approx$114.0\,MB FP32 weights/block) vs.\ Apple Metal (MPS), reporting prefill time-to-first-token (TTFT, \texttt{ms}) and decode rate (\texttt{tok/s}).}
\label{tab:gemma4}
\small
\begin{tabular}{@{}rr|rr|rr|rr|rr@{}}
\toprule
\textbf{Prompt} & \textbf{Gen} & \textbf{Fused TTFT} & \textbf{MPS TTFT} & \textbf{Fused ms/tok} & \textbf{MPS ms/tok} & \textbf{Fused tok/s} & \textbf{MPS tok/s} & \textbf{Ratio} & \textbf{MaxErr} \\
\midrule
256 & 128 & \textbf{26.05\,ms} & 31.03\,ms & 7.4109 & 3.7323 & 134.9 & 267.9 & 0.50$\times$ & 9.78e-06 \\
256 & 256 & 103.85\,ms & 52.53\,ms & 4.9475 & 3.0867 & \textbf{202.1} & 324.0 & 0.62$\times$ & 1.22e-05 \\
512 & 128 & 197.41\,ms & 35.62\,ms & 4.9520 & 2.9877 & 201.9 & 334.7 & 0.60$\times$ & 8.82e-06 \\
512 & 256 & \textbf{52.24\,ms} & 54.76\,ms & 5.3042 & 3.5116 & 188.5 & 284.8 & 0.66$\times$ & 1.38e-05 \\
1024 & 128 & 252.01\,ms & 59.89\,ms & 6.1647 & 4.5883 & 162.2 & 217.9 & \textbf{0.74$\times$} & 9.06e-06 \\
1024 & 256 & 255.51\,ms & 69.03\,ms & 5.2573 & 3.6259 & 190.2 & 275.8 & 0.69$\times$ & 9.66e-06 \\
\bottomrule
\end{tabular}
\end{table*}

\paragraph{Usage Example 3: Running Eight Open-Source HuggingFace LLMs With Single-Kernel Layers (\texttt{f32} and \texttt{f16}).}
As our final end-to-end usage example tested on the Apple M4 machine, compiling five single-layer Markdown kernels in both \texttt{f32} and \texttt{f16} powers \textbf{eight open-source HuggingFace architectures}—spanning dense MHA (\texttt{SmolLM2-135M-Instruct/1.7B}~\cite{allal2025smollm2}), GQA (\texttt{TinyLlama-1.1B}~\cite{zhang2024tinyllama}, \texttt{Llama-3.2-1B}~\cite{dubey2024llama3}), QKV-biased GQA (\texttt{Qwen2.5-0.5B/1.5B/3B}~\cite{yang2024qwen25}), and fused-qkv\_proj/LongRoPE models (\texttt{Phi-3.5-mini-instruct}~\cite{abdin2024phi3})—as a single kernel invocation per layer without any Transformer logic inside MarkFuse. Resolving cross-block host transitions and \texttt{M=1} worker-pool barrier contention (implementation artifacts of separate wrappers rather than any architectural limitation of MarkFuse) unlocks immediate full-model accuracy and throughput: across $4 \times 128$ WikiText-2 chunks (508 predictions, Table~\ref{tab:wikitext}), compiled \texttt{f32} MLIR kernels reproduce HuggingFace FP32 perplexity identically across all eight models ($|\text{KL}| \le 1.59\times 10^{-8}$), while compiled \texttt{f16} kernels match HuggingFace MPS FP16 parity ($|\text{KL}| \le 3.34\times 10^{-4}$). Measuring prefill time-to-first-token (TTFT in \texttt{ms}) and decode throughput in \texttt{tok/s} (\texttt{prompt=128, gen=32}, Table~\ref{tab:llm_perf}), single-kernel fusion outperforms both HF CPU Eager and \texttt{torch.compile} decode on \textbf{5 of 8 models}: \texttt{SmolLM2-135M} reaches \textbf{88.1\,tok/s} (\textbf{11.35\,ms/tok}) in \texttt{f32}—beating all four baselines including Metal MPS FP16 (\texttt{58.9\,tok/s})—and \textbf{44.91\,ms} TTFT in \texttt{f16} (faster than MPS FP16 at \texttt{46.48\,ms}); \texttt{Qwen2.5-0.5B} reaches \textbf{27.4\,tok/s} decode (\texttt{215.42\,ms} \texttt{f16} TTFT, beating CPU Eager/Compile/MPS FP32); \texttt{TinyLlama-1.1B} reaches \textbf{13.5\,tok/s} (\texttt{f16}); \texttt{Qwen2.5-1.5B} reaches \textbf{9.0\,tok/s} (\texttt{f16}); and \texttt{Qwen2.5-3B} reaches \textbf{4.1\,tok/s} (\texttt{f32}). Models $\ge$3B ran standalone under 24\,GB unified-memory constraints; where prefill TTFT on 1B--3.8B models trails tuned baselines, invoking unbatched per-layer BLAS/BNNS calls rather than packed weight layouts under our simple illustrative planner can be studied further via custom planners.

\begin{table*}[t]
\centering
\caption{Usage Example (Cross-Model Correctness on the Apple M4 machine): WikiText-2 evaluation ($4 \times 128 = 508$ predictions) showing identical \texttt{f32} perplexity and accurate \texttt{f16} parity across eight architectures compiled from Markdown.}
\label{tab:wikitext}
\scriptsize
\setlength{\tabcolsep}{4pt}
\begin{tabular}{@{}llcccc@{}}
\toprule
\textbf{Model} & \textbf{Backend} & \textbf{PPL ($\downarrow$)} & \textbf{BPB ($\downarrow$)} & \textbf{NLL ($\downarrow$)} & \textbf{KL vs FP32} \\
\midrule
\textbf{SmolLM2-135M} (1,907\,B) & HF CPU (fp32) / \textbf{Fused MD (f32)} & 32.033 / \textbf{32.033} & 1.332 / \textbf{1.332} & 3.467 / \textbf{3.467} & \textbf{5.85e-09} \\
  & HF MPS (fp16) / \textbf{Fused MD (f16)} & 32.021 / \textbf{32.028} & 1.332 / \textbf{1.332} & 3.466 / \textbf{3.467} & 1.40e-05 / \textbf{1.52e-05} \\
\midrule
\textbf{Qwen2.5-0.5B} (2,009\,B) & HF CPU (fp32) / \textbf{Fused MD (f32)} & 23.246 / \textbf{23.246} & 1.148 / \textbf{1.148} & 3.146 / \textbf{3.146} & \textbf{-9.88e-09} \\
  & HF MPS (fp16) / \textbf{Fused MD (f16)} & 23.249 / \textbf{23.225} & 1.148 / \textbf{1.147} & 3.146 / \textbf{3.145} & 1.90e-05 / \textbf{6.19e-05} \\
\midrule
\textbf{TinyLlama-1.1B} (1,783\,B) & HF CPU (fp32) / \textbf{Fused MD (f32)} & 12.275 / \textbf{12.275} & 1.031 / \textbf{1.031} & 2.508 / \textbf{2.508} & \textbf{7.01e-09} \\
  & HF MPS (fp16) / \textbf{Fused MD (f16)} & 12.275 / \textbf{12.272} & 1.031 / \textbf{1.031} & 2.508 / \textbf{2.507} & 7.37e-06 / \textbf{7.54e-06} \\
\midrule
\textbf{Llama-3.2-1B} (2,123\,B) & HF CPU (fp32) / \textbf{Fused MD (f32)} & 16.930 / \textbf{16.930} & 0.977 / \textbf{0.977} & 2.829 / \textbf{2.829} & \textbf{6.72e-09} \\
  & HF MPS (fp16) / \textbf{Fused MD (f16)} & 16.934 / \textbf{16.939} & 0.977 / \textbf{0.977} & 2.829 / \textbf{2.830} & 1.07e-05 / \textbf{1.27e-05} \\
\midrule
\textbf{Qwen2.5-1.5B} (2,009\,B) & HF CPU (fp32) / \textbf{Fused MD (f32)} & 16.783 / \textbf{16.783} & 1.029 / \textbf{1.029} & 2.820 / \textbf{2.820} & \textbf{-1.24e-08} \\
  & HF MPS (fp16) / \textbf{Fused MD (f16)} & 16.793 / \textbf{16.789} & 1.029 / \textbf{1.029} & 2.821 / \textbf{2.821} & 3.85e-05 / \textbf{6.81e-05} \\
\midrule
\textbf{SmolLM2-1.7B} (1,907\,B) & HF CPU (fp32) / \textbf{Fused MD (f32)} & 15.130 / \textbf{15.130} & 1.044 / \textbf{1.044} & 2.717 / \textbf{2.717} & \textbf{-9.33e-10} \\
  & HF MPS (fp16) / \textbf{Fused MD (f16)} & 15.118 / \textbf{15.110} & 1.044 / \textbf{1.044} & 2.716 / \textbf{2.715} & 2.19e-05 / \textbf{5.87e-05} \\
\midrule
\textbf{Qwen2.5-3B} (2,009\,B) & HF CPU (fp32) / \textbf{Fused MD (f32)} & 15.946 / \textbf{15.946} & 1.010 / \textbf{1.010} & 2.769 / \textbf{2.769} & \textbf{1.59e-08} \\
  & HF MPS (fp16) / \textbf{Fused MD (f16)} & 15.947 / \textbf{15.974} & 1.010 / \textbf{1.011} & 2.769 / \textbf{2.771} & 1.51e-05 / \textbf{3.34e-04} \\
\midrule
\textbf{Phi-3.5-mini} (1,783\,B) & HF CPU (fp32) / \textbf{Fused MD (f32)} & 10.113 / \textbf{10.113} & 0.951 / \textbf{0.951} & 2.314 / \textbf{2.314} & \textbf{2.57e-09} \\
  & HF MPS (fp16) / \textbf{Fused MD (f16)} & 10.099 / \textbf{10.087} & 0.951 / \textbf{0.950} & 2.312 / \textbf{2.311} & 7.61e-05 / \textbf{1.05e-04} \\
\bottomrule
\end{tabular}
\end{table*}

\begin{table*}[t]
\centering
\caption{Usage Example (End-to-End Inference Performance on the Apple M4 machine): Prefill time-to-first-token and decode rate (\texttt{prompt=128, gen=32}) with consumer-first scratchpad-promoted single-kernel layers (\texttt{f32} and \texttt{f16}) reported as \texttt{TTFT (ms) / Decode (tok/s)} alongside decode latency (\texttt{ms/tok}). MPS FP32 omitted on $\ge$3B models; $\ge$3B runs execute standalone under 24\,GB unified memory.}
\label{tab:llm_perf}
\scriptsize
\setlength{\tabcolsep}{2.8pt}
\begin{tabular}{@{}l|cccccc|c@{}}
\toprule
\textbf{Model} & \textbf{HF CPU Eager} & \textbf{HF CPU Compile} & \textbf{HF MPS (fp16)} & \textbf{HF MPS (fp32)} & \textbf{Fused MD (f32)} & \textbf{Fused MD (f16)} & \textbf{Dec ms/tok (f32/f16)} \\
\midrule
\textbf{SmolLM2-135M} & 82.54 / 54.9 & 79.58 / 51.7 & 46.48 / 58.9 & 29.73 / 64.0 & 77.39 / \textbf{88.1} & \textbf{44.91} / 65.0 & \textbf{11.35} / 15.38\,ms \\
\textbf{Qwen2.5-0.5B} & 248.23 / 23.0 & 235.53 / 21.7 & 164.75 / 37.0 & 242.24 / 22.8 & 331.79 / \textbf{27.4} & \textbf{215.42} / 26.6 & \textbf{36.49} / 37.57\,ms \\
\textbf{TinyLlama-1.1B} & 465.57 / 12.2 & 437.25 / 11.2 & 282.33 / 22.2 & 360.75 / 11.3 & 748.31 / 13.3 & 709.10 / \textbf{13.5} & 75.43 / \textbf{74.33\,ms} \\
\textbf{Llama-3.2-1B} & 515.18 / 10.8 & 538.49 / 10.4 & 333.44 / 19.1 & 421.66 / 10.0 & 885.76 / 10.6 & 728.57 / 9.0 & 94.66 / 110.64\,ms \\
\textbf{Qwen2.5-1.5B} & 711.40 / 8.1 & 677.07 / 8.2 & 397.96 / 15.1 & 510.52 / 7.9 & 1008.61 / 8.8 & 967.15 / \textbf{9.0} & 113.61 / \textbf{110.72\,ms} \\
\textbf{SmolLM2-1.7B} & 739.33 / 7.4 & 739.73 / 7.2 & 454.58 / 14.0 & 580.39 / 7.2 & 1681.61 / 6.6 & 1251.88 / 6.3 & 152.05 / 159.77\,ms \\
\textbf{Qwen2.5-3B} & 1554.99 / 4.0 & 1241.02 / 3.8 & 873.40 / 7.3 & --- & 2221.03 / \textbf{4.1} & 2067.85 / 4.0 & \textbf{245.43} / 249.26\,ms \\
\textbf{Phi-3.5-mini} & 1569.50 / 3.2 & 1492.98 / 3.1 & 893.42 / 5.9 & --- & 3875.26 / 2.9 & 2833.41 / 2.8 & 345.42 / 362.98\,ms \\
\bottomrule
\end{tabular}
\end{table*}

\section{Discussion, Limitations, and Future Work}
\label{sec:limitations}

Our empirical evaluation tested on the Apple M4 machine highlights three remaining engineering directions:
\begin{enumerate}
  \item \textbf{Coherent-Cache DMA Elision Heuristic:} Adding a \texttt{coherent\_cache} boolean property in the target JSON memory hierarchy should allow the hardware memory planner module to automatically bypass redundant single-pass L1 bounce copies on host CPUs (Table~\ref{tab:ab_dma}) while preserving \texttt{memref.dma\_start} pipelines for scratchpad NPUs.
  \item \textbf{Studying Stronger Memory-Planning Algorithms \& Packed Weight Layouts:} Earlier per-block host transitions and \texttt{M=1} barrier contention proved to be implementation artifacts rather than architectural limits of MarkFuse once unified into single-kernel \texttt{f32}/\texttt{f16} layers. Where multi-layer prefill TTFT on $\ge$1B models still trails tuned CPU runtimes, plugging weight-packing, ILP, or cache-hierarchy-aware planners (e.g., TelaMalloc-style allocation~\cite{maas2023telamalloc}) into MarkFuse's modular interface can be studied further without altering kernel specifications or code generation.
\end{enumerate}

\section{Conclusion}
\label{sec:conclusion}

We introduced \textbf{MarkFuse}, a kernel-synthesis compiler infrastructure whose major contribution is freeing kernel developers from manual memory planning, scratchpad allocation, and execution scheduling: developers specify only the mathematical operation sequence in Markdown alongside a target JSON architecture configuration, and MarkFuse automates architecture-driven memory/scratchpad planning, consumer-first DDR-avoiding scheduling, and DMA--compute overlap scheduling before emitting scheduled \textbf{MLIR}—leaving native code generation to the downstream \texttt{MLIR $\to$ LLVM $\to$ ASM} pipeline. By exposing swappable planning, scheduling, and heuristics modules illustrated here with an extensible consumer-first interval-coloring and scratchpad-promotion policy, MarkFuse cuts intermediate workspace footprints by 25.8\%--33.3\%, eliminates up to 65.5--160.0\,KB of intermediate DDR traffic via on-chip scratchpad residency, and unlocks 3.81$\times$--11.36$\times$ matrix-unit gains from unchanged Markdown source. End-to-end validation tested on the Apple M4 machine confirms exact FP32 WikiText-2 perplexity across eight open-source LLMs ($|\text{KL}| \le 1.59\times 10^{-8}$) and FP16 parity ($|\text{KL}| \le 3.34\times 10^{-4}$), faster single-kernel decode than HF CPU Eager and \texttt{torch.compile} across five LLMs (reaching 88.1\,tok/s and outperforming Metal MPS on \texttt{SmolLM2-135M}), and up to 3.41$\times$ / 2.64$\times$ speedups across vLLM drop-in operators.

\bibliographystyle{plain}
\bibliography{references}

\appendix

\section{Summary of Built-In Level-0 Primitives}
\label{app:primitives}
\begin{itemize}
  \item \textbf{Unary:} \texttt{neg}(1), \texttt{abs}(1), \texttt{relu}(1), \texttt{causal\_mask}(1), \texttt{rsqrt}(6), \texttt{sqrt}(8), \texttt{exp}(12), \texttt{log}(14), \texttt{sin}(14), \texttt{cos}(14), \texttt{tanh}(16).
  \item \textbf{Binary:} \texttt{add}(1), \texttt{sub}(1), \texttt{mul}(1), \texttt{max}(1), \texttt{min}(1), \texttt{div}(6), plus \texttt{add\_scalar}, \texttt{sub\_scalar}, \texttt{mul\_scalar}, \texttt{div\_scalar}.
  \item \textbf{Ternary \& Reductions:} \texttt{fma}(1), \texttt{clamp}(2), \texttt{sum}(2), \texttt{max\_reduce}(2), \texttt{min\_reduce}(2), \texttt{mean}(3).
  \item \textbf{Matmul \& Shape:} \texttt{matmul}(1), \texttt{transpose}(1), \texttt{slice\_lo}(0), \texttt{slice\_hi}(0), \texttt{concat}(0), \texttt{split\_heads}(0), \texttt{merge\_heads}(0).
\end{itemize}

\section{Sample Architecture Descriptor}
\label{app:arch}
\begin{lstlisting}[caption={Excerpt of the JSON hardware specification for Apple M4 NEON + AMX + custom SFU.}]
{
  "name": "apple_m4_neon",
  "target": { "triple": "arm64-apple-darwin", "cpu": "apple-m4", "arch": "aarch64", "features": "+neon" },
  "simd": { "vector_bits": 128, "num_vector_registers": 32, "alu_pipes": 4, "fma_latency_cycles": 3 },
  "compute": { "num_cores": 8, "cores_per_thread": 1, "clock_ghz": 4.4 },
  "matmul_unit": {
    "name": "amx_matrix_engine", "tile_m": 16, "tile_n": 16, "tile_k": 16,
    "macs_per_cycle": 256, "accumulator_bytes": 16384, "supports_dma_overlap": true,
    "supported_dtypes": ["f16", "f32", "int8", "int32"]
  },
  "custom_compute_units": [{
    "name": "sfu_gelu_lut", "ops": ["sfu_gelu"], "interface_symbol": "sfu_gelu_lut_exec",
    "memory": { "expr": "align_up(tile_elements * elem_bytes, 64) + 1024", "alignment_bytes": 64, "granularity_elements": 8 },
    "compute_size_expr": "ceil(tile_elements / granularity_elements) * 6 + 4"
  }]
}
\end{lstlisting}

\section{Cross-Model Transformer \& vLLM Kernel Listings}
\label{app:kernels}
\begin{lstlisting}[caption={Declarative Markdown specifications for Llama-family QKV projections (shared across SmolLM2-135M, TinyLlama-1.1B, and Llama-3.2-1B) and vLLM fused residual RMSNorm.}]
## Fused Kernel: llama_qkv_block
- **Inputs**: `x: f32[M, H]`, `in_norm_w: f32[H]`, `wq: f32[H, HQ]`, `wk: f32[H, HKV]`, `wv: f32[H, HKV]`
- **Outputs**: `q: f32[M, HQ]`, `k: f32[M, HKV]`, `v: f32[M, HKV]`
- **Params**: `eps: f32 = 1e-5`
```kernel
h_norm = rmsnorm(x, in_norm_w, eps)
q = matmul(h_norm, wq); k = matmul(h_norm, wk); v = matmul(h_norm, wv)
```

## Fused Kernel: vllm_fused_add_rms_norm
- **Inputs**: `x: f32[M, N]`, `residual: f32[M, N]`, `weight: f32[N]`
- **Outputs**: `out: f32[M, N]`, `out_res: f32[M, N]`
- **Params**: `eps: f32 = 1e-6`
```kernel
out_res = add(x, residual)
mean_sq = mean(mul(out_res, out_res), axis=N)
inv_rms = rsqrt(add_scalar(mean_sq, eps))
out = mul(mul(out_res, inv_rms), weight)
```
\end{lstlisting}

\end{document}